\documentclass[preprint,preprintnumbers, prd, floatfix, superscriptaddress,nofootinbib] {revtex4-1}
\usepackage{epsfig}
\usepackage{subfigure}
\usepackage{dcolumn}
\usepackage{bm}
\usepackage[usenames ,dvipsnames]{xcolor}
\usepackage{slashed}
\usepackage{graphicx,color}
\usepackage{hyperref}

\begin{document}
\title{A comprehensive analysis of two-body doubly\\ charmful baryonic $B$ decays}

\author{Juan Wang}
\email{wjuanmm@163.com}
\affiliation{School of Physics and Electronic Engineering,
Shanxi Normal University, Taiyuan 030031, China}
\affiliation{Department of Physics,
Changzhi University, Changzhi 046011, China}

\author{Xu Chen}
\email{2991608926@qq.com}
\affiliation{School of Physics and Electronic Engineering,
Shanxi Normal University, Taiyuan 030031, China}

\author{Chong-Chung Lih}
\email{cclih123@gmail.com}
\affiliation{School of Fundamental Physics and Mathematical Sciences,
Hangzhou Institute for Advanced Study, UCAS, Hangzhou 310024, China}

\author{Yu-Kuo Hsiao}
\email{yukuohsiao@gmail.com}
\affiliation{School of Physics and Electronic Engineering, Shanxi Normal University, Taiyuan 030031, China}
\affiliation{Tsung-Dao Lee Institute, Shanghai Jiao Tong University, Shanghai 201210, China}
\date{\today}

\begin{abstract}
We investigate doubly charmful two-body baryonic $B$ decays and derive
$SU(3)_f$ amplitude relations for three classes of charmed-baryon pairs:
${\bf B}_{\bar 3c}\bar{\bf B}'_{\bar 3c}$,
${\bf B}_{6c}\bar{\bf B}'_{\bar 3c}+{\bf B}_{\bar 3c}\bar{\bf B}'_{6c}$, and
${\bf B}_{6c}\bar{\bf B}'_{6c}$.
We find modest $SU(3)_f$ breaking of about $10\%$ per strange quark or antiquark
in the $W$-emission amplitudes, yielding
${\cal B}(\bar B^0\to\Xi_c^+\bar\Lambda_c^-)=(4.92^{+1.13}_{-0.87})\times10^{-4}$ and
${\cal B}(B^-\to\Xi_c^0\bar\Lambda_c^-)=(5.32^{+1.22}_{-0.94})\times10^{-4}$.
In our $SU(3)_f$ framework, $W$-exchange contributions vanish for decays
in the second class. The two sets of channels in this class admit a common
description owing to their similar $W$-emission topologies.
The measured decays $B^-\to\Xi_c^{*+}\bar\Sigma_c^{--}$ and
$\bar B^0\to\Xi_c^{*0}\bar\Sigma_c^0$ have the largest branching fractions
in the third class, reflecting the $\sqrt{2}$ enhancement of their amplitudes
implied by the $SU(3)_f$ relations.
We predict ${\cal B}(\bar B^0\to\Sigma_c^0\bar\Sigma_c^0)\sim10^{-4}$,
making this $b\to c\bar c d$ channel promising for experimental searches.
For the pure $W$-exchange channels, we predict
$R_s={\cal B}(\bar B_s^0\to\Sigma_c^+\bar\Sigma_c^-)/
{\cal B}(\bar B_s^0\to\Lambda_c^+\bar\Lambda_c^-)=0.8\pm0.3$ and
$R_d={\cal B}(\bar B^0\to\Xi_c^{*+}\bar\Xi_c^{*-})/
{\cal B}(\bar B^0\to\Xi_c^+\bar\Xi_c^-)=0.6^{+0.3}_{-0.2}$.
Long-distance rescattering yields $R_s^{\rm LD}\sim0.1$ and
$R_d^{\rm LD}\sim0.001$.
Measurements of these ratios can distinguish short-distance $W$-exchange
from long-distance rescattering.
\end{abstract}

\maketitle
\section{introduction}
In two-body baryonic $B$ decays, whether the $W$-exchange ($W_{\rm ex}$) topology
can be neglected has long been an important issue~\cite{Huang:2021qld,Hsiao:2023mud,
Hsiao:2019wyd,Hsiao:2014zza}. The decay $\bar B^0\to \Lambda_c^+\bar\Lambda_c^-$
has been proposed as a crucial testing ground~\cite{Hsiao:2023mud},
since a theoretical calculation based solely on
the internal $W$-emission ($W_{\rm em}$) topology overestimates
the observed branching fraction~\cite{LHCb:2014scu,Belle:2007lyc}.
Once the $W_{\rm ex}$ contribution is included,
its destructive interference with the $W_{\rm em}$ amplitude
substantially improves the agreement between theory and experiment.
Further support comes from the pure-$W_{\rm ex}$ decay
$\bar B_s^0\to\Lambda_c^+\bar\Lambda_c^-$,
for which the sizable branching fraction has been predicted~\cite{Hsiao:2023mud}, and
has recently been confirmed experimentally~\cite{LHCb:2025ueu}.
Taken together, these results demonstrate that the $W_{\rm ex}$ topology,
although often neglected~\cite{Chua:2022wmr,Chernyak:1990ag,Ball:1990fw,
Cheng:2005vd,Cheng:2009yz,Cheng:2014qxa,
Chang:2001jt,Cheng:2001tr,Chua:2013zga,Cheng:2002sa,He:2006vz},
can play an essential role in two-body baryonic $B$ decays.

Subsequent studies have reinforced this conclusion~\cite{Rui:2024xgc,
Rui:2026eaa,Chua:2026awd,Chua:2026hpc},
supporting sizable $W_{\rm ex}$ contributions to both $\bar B^0\to\Lambda_c^+\bar\Lambda_c^-$
and $\bar B_s^0\to\Lambda_c^+\bar\Lambda_c^-$, with destructive interference
between the two topologies in the former decay.
Meanwhile, sizable $SU(3)_f$-breaking effects have been invoked
to enhance the branching fractions of
$\bar B^0(B^-)\to\Xi_c^{+(0)}\bar\Lambda_c^-$~\cite{Chua:2026awd,Chua:2026hpc}.
Alternatively, long-distance hadronic rescattering has been proposed as a mechanism
for $B\to{\bf B}_c\bar{\bf B}'_c$ decays~\cite{Chen:2006fsa,Geng:2024uxp,Duan:2026gly}.
It is therefore crucial to establish whether the observed decay patterns
are predominantly governed by short-distance weak topologies
or long-distance hadronic rescattering.

In the $B\to{\bf B}_c\bar {\bf B}'_c$ decays,
the charmed baryon pair ${\bf B}_c\bar {\bf B}'_c$ can be classified into three categories:
(i)~${\bf B}_{\bar 3c}\bar{\bf B}'_{\bar 3c}$,
(ii)~${\bf B}_{6c}\bar{\bf B}'_{\bar 3c}+{\bf B}_{\bar 3c}\bar{\bf B}'_{6c}$, and
(iii)~${\bf B}_{6c}\bar{\bf B}'_{6c}$, where ${\bf B}_{\bar 3c(6c)}$ denotes
an anti-triplet (sextet) charmed baryon.
All experimentally observed $B\to{\bf B}_c\bar{\bf B}'_c$ decays belonged to the first category,
including $\bar B^{0}(B^-)\to \Xi_c^{+(0)}\bar \Lambda_c^-$ and
$\bar B_{(s)}^0\to \Lambda_c^+\bar \Lambda_c^-$~\cite{Belle:2007lyc,LHCb:2014scu},
where the latter branching fractions have been more improved by the LHCb~\cite{LHCb:2025ueu}.
Until very recently, the observations by the Belle and Belle~II Collaborations
have provided the first experimental access to the second and third categories.
Explicitly, the improved and newly observed branching fractions
are given by~\cite{LHCb:2025ueu,Belle:2019pze,Belle:2025nup,Belle-II:2026ynf}
\begin{eqnarray}
{\cal B}(\bar B^0\to \Lambda_c^+\bar \Lambda_c^-)
&=&(1.01^{+0.27}_{-0.08}\pm 0.15)\times 10^{-5}\,,\nonumber\\
{\cal B}(\bar B_s^0\to \Lambda_c^+\bar \Lambda_c^-)
&=&(0.50\pm 0.13\pm 0.05\pm 0.08)\times 10^{-4}\,,\nonumber\\
{\cal B}(B^-\to \Xi_c^{*0}\bar \Lambda_c^-)
&=&(3.4\pm 2.0\pm 0.4)\times 10^{-4}\,,\nonumber\\
{\cal B}(B^-\to \Xi_c^{+}\bar \Sigma_c^{--})
&=&(5.74\pm 1.11\pm 0.42^{+2.47}_{-1.53})\times 10^{-4}\,,\nonumber\\
{\cal B}(\bar B^0\to \Xi_c^{0}\bar \Sigma_c^{0})
&=&(4.83\pm 1.12\pm 0.37^{+0.72}_{-0.60})\times 10^{-4}\,,\nonumber\\
{\cal B}(B^-\to \Xi_c^{*+}\bar \Sigma_c^{--})
&=&(16.8\pm 3.1\pm 1.2^{+14.9}_{-\;\,5.4})\times 10^{-4}\,,\nonumber\\
{\cal B}(\bar B^0\to \Xi_c^{*0}\bar \Sigma_c^{0})
&=&(12.8\pm 3.2\pm 1.0^{+3.0}_{-2.1})\times 10^{-4}\,,
\end{eqnarray}
where the first two modes belong to $B\to{\bf B}_{3c}\bar{\bf B}'_{\bar 3c}$, and
the second three modes correspond to $B\to{\bf B}_{6c}\bar{\bf B}'_{\bar 3c}
+{\bf B}_{\bar 3c}\bar{\bf B}'_{6c}$, whereas the last two correspond to $B\to{\bf B}_{6c}\bar{\bf B}'_{6c}$.
These newly observed decay modes provide an ideal opportunity to test the underlying decay mechanisms.
Motivated by these experimental developments, we present a comprehensive analysis of the three classes of
$B\to{\bf B}_c\bar{\bf B}'_c$ decays. Such a global study will enable
stringent tests of $SU(3)$ flavor [$SU(3)_f$] symmetry and help distinguish the contributions
of the short-distance $W_{\rm em}$ and $W_{\rm ex}$ topologies
from those of the long-distance rescattering mechanism.

\section{Formalism}
%
\begin{figure}[t!]
\centering
\includegraphics[width=3in]{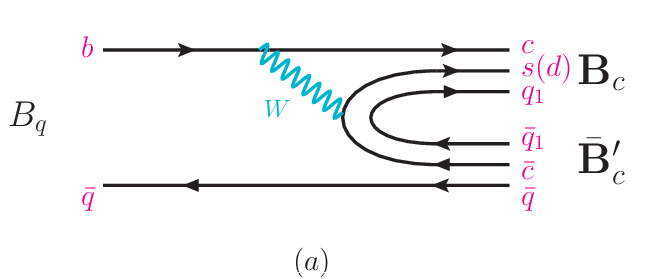}
\includegraphics[width=2.9in]{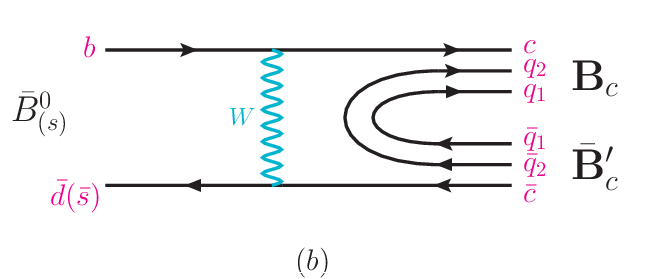}
\caption{Feynman diagrams of $B\to{\bf B}_c{\bf \bar B}'_c$ decays:
(a) internal $W$-emission processes,
with ${\bf B}_c{\bf \bar B}'_c={\bf B}_{\bar 3c}\bar{\bf B}'_{\bar 3c}$,
${\bf B}_{6c}\bar{\bf B}'_{\bar 3c}+{\bf B}_{\bar 3c}\bar{\bf B}'_{6c}$, and
${\bf B}_{6c}\bar{\bf B}'_{6c}$, and (b) $W$-exchange processes,
with ${\bf B}_c{\bf \bar B}'_c={\bf B}_{\bar 3c}\bar{\bf B}'_{\bar 3c}$ and
${\bf B}_{6c}\bar{\bf B}'_{6c}$.}\label{fig1}
\end{figure}
%
Two-body doubly charmful $B$ decays, $B\to{\bf B}_c\bar {\bf B}'_c$, where
${\bf B}_c\bar {\bf B}'_c={\bf B}_{\bar 3c}\bar{\bf B}'_{\bar 3c}$,
${\bf B}_{6c}\bar{\bf B}'_{\bar 3c}+{\bf B}_{\bar 3c}\bar{\bf B}'_{6c}$, and
${\bf B}_{6c}\bar{\bf B}'_{6c}$, are induced by the quark-level weak transition
$b\to c\bar c q$, with $q=(s,d)$. The corresponding effective Hamiltonian is
given by~\cite{Buchalla:1995vs,Buras:1998raa}
\begin{eqnarray}\label{Heff}
{\cal H}_{\rm eff}&=&\frac{G_F}{\sqrt 2}\,\lambda_q
\bigg[c_1(\bar q c)_{V-A}(\bar c b)_{V-A}+c_2(\bar q_\beta c_\alpha)_{V-A}
(\bar c_\alpha b_\beta)_{V-A}\bigg]\,,
\end{eqnarray}
where $\lambda_q\equiv V_{cb}V_{cq}^*$, with $V_{cb}$ and $V_{cq}^*$ being
the Cabibbo-Kobayashi-Maskawa (CKM) matrix elements, and
$c_{1,2}$ are the scale-dependent Wilson coefficients. We define
$(\bar q_1 q_2)_{V-A}\equiv\bar q_1\gamma_\mu(1-\gamma_5)q_2$, while
$(\alpha,\beta)$ denote the color indices.

The decays $B\to{\bf B}_c\bar {\bf B}'_c$ proceed through
the internal $W$-emission and the $W$-exchange subprocesses,
as illustrated in Figs.~\ref{fig1}(a) and (b), respectively.
Exploiting the $SU(3)_f$ symmetry, these topological diagrams are parameterized by
a set of topological amplitudes, in terms of which the decay amplitudes for
all $B\to{\bf B}_c\bar {\bf B}'_c$ channels can be expressed.
Neglecting the Lorentz structure of the effective Hamiltonian in Eq.~(\ref{Heff}),
the non-vanishing components of $H\equiv {\cal H}_{\rm eff}/(G_F/\sqrt 2)$
in the $SU(3)_f$ representation are given by
$(H^2,H^3)=(\lambda_{d},\lambda_{s})$~\cite{Pan:2020qqo}.
The $B$-meson anti-triplet is represented as $B(B_i)=(B^-,\bar B^0,\bar B^0_s)$,
while the charmed-baryon anti-triplet and sextet are given by~\cite{Geng:2017mxn}
\begin{eqnarray}\label{B3cB6c}
{\bf B}_{\bar 3c}({\bf B}_{\bar 3c}^{ij})=\left(\begin{array}{ccc}
0& \Lambda_c^+ & \Xi_c^+\\
-\Lambda_c^+&0&\Xi_c^0 \\
-\Xi_c^+&-\Xi_c^0&0
\end{array}\right)\,,\;
{\bf B}_{6c}({\bf B}_{6c}^{ij})=\left(\begin{array}{ccc}
\Sigma^{++}_{c}& \frac{1}{\sqrt{2}}\Sigma^{+}_{c} & \frac{1}{\sqrt{2}}\Xi^{*+}_{c}\\
\frac{1}{\sqrt{2}}\Sigma^{+}_{c} &\Sigma^0_c  & \frac{1}{\sqrt{2}}\Xi^{*0}_{c}\\
\frac{1}{\sqrt{2}}\Xi^{*+}_{c} & \frac{1}{\sqrt{2}}\Xi^{*0}_{c} &\Omega^0_c
\end{array}\right)\,.
\end{eqnarray}
Using the $SU(3)_f$ representation, we construct the decay amplitudes
by contracting the flavor indices of the initial $B$ meson, the effective Hamiltonian,
and the final-state charmed baryon and antibaryon as~\cite{Hsiao:2023mud,Pan:2020qqo}
\begin{eqnarray}\label{su3amp}
&&
{\cal M}(B\to{\bf B}_{\bar 3c}\bar{\bf B}'_{\bar 3c})=
c' B_i H^j {\bf B}_{\bar 3c\;jk} {\bf \bar B}^{\prime\;ik}_{\bar 3c}+
e B_i H^i {\bf B}_{\bar 3c\;jk} {\bf \bar B}^{\prime\;jk}_{\bar 3c}\;,\nonumber\\
&&
{\cal M}(B\to{\bf B}_{6c}\bar{\bf B}'_{\bar 3c}+{\bf B}_{\bar 3c}\bar{\bf B}'_{6c})=
\bar c^{\prime} B_i H^j {\bf B}_{6c\;jk} {\bf \bar B}^{\prime\;ik}_{\bar 3c}+
\bar c^{\prime\prime} B_i H^j {\bf B}_{\bar 3c\;jk} {\bf \bar B}^{\prime\;ik}_{6c}\,,\nonumber\\
&&
{\cal M}(B\to{\bf B}_{6c}\bar{\bf B}'_{6c})=
\hat c' B_i H^j {\bf B}_{6c\;jk} {\bf \bar B}^{\prime\;ik}_{6c}+
\hat e B_i H^i {\bf B}_{6c\;jk} {\bf \bar B}^{\prime\;jk}_{6c}\;.
\end{eqnarray}
Here, the parameters $(c',\bar c',\bar c^{\prime\prime},\hat c')$ correspond to
the internal $W$-emission topology depicted in Fig.~\ref{fig1}(a), associated with
the final-state baryon pairs ${\bf B}_{\bar 3c}\bar{\bf B}'_{\bar 3c}$,
${\bf B}_{6c}\bar{\bf B}'_{\bar 3c}$, ${\bf B}_{\bar 3c}\bar{\bf B}'_{6c}$,
and ${\bf B}_{6c}\bar{\bf B}'_{6c}$, respectively.
The parameters $(e,\hat e)$ describe the $W$-exchange topology shown in
Fig.~\ref{fig1}(b), corresponding to ${\bf B}_{\bar 3c}\bar{\bf B}'_{\bar 3c}$
and ${\bf B}_{6c}\bar{\bf B}'_{6c}$, respectively.
For the $B\to{\bf B}_{6c}\bar{\bf B}'_{\bar 3c}+{\bf B}_{\bar 3c}\bar{\bf B}'_{6c}$
decays, the sextet and antitriplet charmed baryons are symmetric
and antisymmetric under the interchange of their light-flavor indices, respectively.
Consequently, owing to the orthogonality of their flavor tensors,
the corresponding contraction in the $W$-exchange topology vanishes,
implying that the $e$-type parameters do not contribute to these decays.

The $SU(3)_f$ symmetry is exact in the limit where the three light quarks
$u$, $d$, and $s$ have equal masses.
In reality, the strange quark is considerably heavier than the up and down quarks,
leading to $SU(3)_f$ symmetry breaking.
We follow Refs.~\cite{Gronau:1995hm,Hsiao:2020iwc,Wang:2023uea}
to estimate the associated $SU(3)_f$-breaking effects
by counting the strange and anti-strange quarks in the corresponding topological diagrams.
Specifically, three possible sources of $SU(3)_f$ breaking are considered:
(1)~the spectator $\bar s$ quark in the $\bar B_s^0$ meson,
(2)~the $s$ quark produced in the weak $b\to c\bar c s$ transition, and
(3)~the gluon-induced $s\bar s$ pair entering the final-state charmed baryon pair.

%
\begin{table}[t]
\caption{The left and right panels present the $B\to{\bf B}_c\bar{\bf B}'_c$ decays induced by
the $b\to c\bar c s$ and $b\to c\bar c d$ transitions, respectively.
From top to bottom, the three rows list the $SU(3)_f$ relations for the
$B\to{\bf B}_{\bar 3c}\bar{\bf B}'_{\bar 3c}$, $B\to{\bf B}_{6c}\bar{\bf B}'_{\bar 3c}
+{\bf B}_{\bar 3c}\bar{\bf B}'_{6c}$, and $B\to{\bf B}_{6c}\bar{\bf B}'_{6c}$ decays, respectively.}\label{tab0}
{
\scriptsize
\begin{tabular}{|l|c|}
\hline
Decay channel & $SU(3)_f$ relation\\
\hline\hline
$\bar B^0\to \Xi_c^+\bar\Lambda_c^-$
& $-\lambda_{cs}c'_{1s}$\\
$B^-\to \Xi_c^0\bar\Lambda_c^-$
& $\lambda_{cs}c'_{1s}$\\
$\bar B_s^0\to \Xi_c^{+(0)}\bar\Xi_c^{-(0)}$
& $-\lambda_{cs}(2e_{3s}+c'_{2s})$\\
%
%
$\bar B_s^0\to \Lambda_c^+\bar\Lambda_c^-$
& $-2\lambda_{cs}e_{1s}$\\
&
\\
\hline\hline
$\bar B^0\to \Omega_c^0\bar\Xi_c^0$
& $-\lambda_{cs}\bar c'_{3s}$\\
$\bar B^0\to \Xi_c^{*+}\bar\Lambda_c^-$
& $\lambda_{cs}\bar c'_{1s}/\sqrt{2}$\\
$B^-\to \Omega_c^0\bar\Xi_c^-$
& $-\lambda_{cs}\bar c'_{3s}$\\
$B^-\to \Xi_c^{*0}\bar\Lambda_c^-$
& $-\lambda_{cs}\bar c'_{1s}/\sqrt{2}$\\
$\bar B_s^0\to \Xi_c^{*+(0)}\bar\Xi_c^{-(0)}$
& $\lambda_{cs}\bar c'_{2s}/\sqrt{2}$\\
%
&
\\
\hline
$B^-\to \Xi_c^+\bar\Sigma_c^{--}$
& $-\lambda_{cs}\bar c^{\prime\prime}_{1s}$\\
$B^-\to \Xi_c^0\bar\Sigma_c^-$
& $-\lambda_{cs}\bar c^{\prime\prime}_{1s}/\sqrt{2}$\\
$\bar B^0\to \Xi_c^0\bar\Sigma_c^0$
& $-\lambda_{cs}\bar c^{\prime\prime}_{1s}$\\
$\bar B^0\to \Xi_c^+\bar\Sigma_c^-$
& $-\lambda_{cs}\bar c^{\prime\prime}_{1s}/\sqrt{2}$\\
$\bar B_s^0\to
\Xi_c^{+(0)}\bar\Xi_c^{*-(*0)}$
& $-\lambda_{cs}\bar c^{\prime\prime}_{2s}/\sqrt{2}$\\
&\\
\hline\hline
$B^-\to \Xi_c^{*+}\bar\Sigma_c^{--}$
& $\lambda_{cs}\hat c'_{1s}/\sqrt{2}$\\
$B^-\to \Xi_c^{*0}\bar\Sigma_c^-$
& $\lambda_{cs}\hat c'_{1s}/2$\\
$B^-\to \Omega_c^0\bar\Xi_c^{*-}$
& $\lambda_{cs}\hat c'_{3s}/\sqrt{2}$\\
$\bar B^0\to \Xi_c^{*+}\bar\Sigma_c^-$
& $\lambda_{cs}\hat c'_{1s}/2$\\
$\bar B^0\to \Xi_c^{*0}\bar\Sigma_c^0$
& $\lambda_{cs} \hat c'_{1s}/\sqrt 2$\\
$\bar B^0\to \Omega_c^0\bar\Xi_c^{*0}$
& $\lambda_{cs}\hat c'_{3s}/\sqrt{2}$\\
$\bar B_s^0\to
\Sigma_c^{(++,+,0)}\bar\Sigma_c^{(--,-,0)}$
& $\lambda_{cs}\hat e_{1s}$\\
$\bar B_s^0\to\Xi_c^{*+(*0)}\bar\Xi_c^{*-(*0)}$
& $\lambda_{cs} (2\hat e_{3s}+\hat c'_{2s})/2$\\
$\bar B_s^0\to \Omega_c^0\bar\Omega_c^0$
& $\lambda_{cs}(\hat e_{5s}+\hat c'_{4s})$\\
&\\
&\\
\hline
\end{tabular}
\begin{tabular}{|l|c|}
\hline
Decay channel &$SU(3)_f$ relation\\
\hline\hline
$\bar B^0\to \Xi_c^0\bar \Xi_c^0$
&$-\lambda_{cd} (2e_{2s}+c'_{2s})$\\
$\bar B^0\to \Xi_c^+\bar \Xi_c^-$
&$-\lambda_{cd}  (2e_{2s})$\\
$\bar B^0\to \Lambda_c^+\bar \Lambda_c^-$
&$-\lambda_{cd}  (2e+c')$\\
$B^-\to \Xi_c^0\bar \Xi_c^-$
&$-\lambda_{cd}  c'_{2s}$\\
$\bar B^0_s\to \Lambda_c^+\bar \Xi_c^-$
&$-\lambda_{cd}  c'_{1s}$\\
\hline\hline
$\bar B^0\to \Xi_c^{*0}\bar \Xi_c^0$
&$-\lambda_{cd} \bar c'_{2s}/\sqrt 2$\\
$\bar B^0\to \Sigma_c^+\bar \Lambda_c^-$
&$\lambda_{cd} \bar c'/\sqrt 2$\\
$B^-\to \Xi_c^{*0}\bar \Xi_c^-$
&$-\lambda_{cd}  \bar c'_{2s}/\sqrt 2$\\
$B^-\to \Sigma_c^{0}\bar \Lambda_c^-$
&$-\lambda_{cd}  \bar c'$\\
$\bar B^0_s\to \Sigma_c^0\bar \Xi_c^0$
&$\lambda_{cd}\bar c'_{1s}$\\
$\bar B^0_s\to \Sigma_c^+\bar \Xi_c^-$
&$\lambda_{cd}\bar c'_{1s}/\sqrt 2$\\
\hline
$B^-\to \Lambda_c^+\bar\Sigma_c^{--}$
&$-\lambda_{cd}  \bar c^{\prime\prime}$\\
$B^-\to \Xi_c^{0}\bar \Xi_c^{*-}$
&$\lambda_{cd}  \bar c^{\prime\prime}_{2s}/\sqrt 2$\\
$\bar B^0\to \Lambda_c^+\bar\Sigma_c^{-}$
&$-\lambda_{cd}  \bar c^{\prime\prime}/\sqrt 2$\\
$\bar B^0\to \Xi_c^0\bar\Xi_c^{*0}$
&$\lambda_{cd}  \bar c^{\prime\prime}_{2s}/\sqrt 2$\\
$\bar B^0_s\to \Lambda_c^+\bar \Xi_c^{*-}$
&$-\lambda_{cd}\bar c^{\prime\prime}_{1s}/\sqrt 2$\\
$\bar B^0_s\to \Xi_c^0\bar \Omega_c^{0}$
&$\lambda_{cd}\bar c^{\prime\prime}_{3s}$\\
\hline\hline
$B^-\to \Sigma_c^{+(0)}\bar \Sigma_c^{--(-)}$
&$\lambda_{cd} \hat c'/\sqrt 2$\\
$B^-\to \Xi_c^{*0}\bar \Xi_c^{*-}$
&$\lambda_{cd} \hat c'_{2s}/2$\\
$\bar B^0\to \Sigma_c^{++}\bar \Sigma_c^{--}$
&$\lambda_{cd} \hat e$\\
$\bar B^0\to \Sigma_c^{+}\bar \Sigma_c^{-}$
&$\lambda_{cd} (2\hat e+\hat c')/2$\\
$\bar B^0\to \Sigma_c^{0}\bar \Sigma_c^{0}$
&$\lambda_{cd} (\hat e+\hat c')$\\
$\bar B^0\to \Xi_c^{*+}\bar \Xi_c^{*-}$
&$\lambda_{cd} \hat e_{2s}$\\
$\bar B^0\to \Xi_c^{*0}\bar \Xi_c^{*0}$
&$\lambda_{cd} (2\hat e_{2s}+\hat c'_{2s})/2$\\
$\bar B^0\to \Omega_c^0\bar \Omega_c^{0}$
&$\lambda_{cd}\hat e_{4s}$\\
$\bar B^0_s\to \Sigma_c^+\bar \Xi_c^{*-}$
&$\lambda_{cd}\hat c'_{1s}/2$\\
$\bar B^0_s\to \Sigma_c^0\bar \Xi_c^{*0}$
&$\lambda_{cd}\hat c'_{1s}/\sqrt 2$\\
$\bar B^0_s\to \Xi_c^{*0}\bar \Omega_c^{0}$
&$\lambda_{cd}\hat c'_{3s}/\sqrt 2$\\
\hline
\end{tabular}}
\end{table}
%
The amplitudes induced by the $b\to c\bar c s$ and $b\to c\bar c d$ transitions in Eq.~(\ref{su3amp})
are expanded and listed in Table~\ref{tab0}.
To estimate the possible $SU(3)_f$-breaking effects in $B\to{\bf B}_c\bar{\bf B}'_c$ decays,
we introduce the subscripts $ns$ for the $c'$-type parameters
$(c'_{ns},\bar c'_{ns},\bar c^{\prime\prime}_{ns},\hat c'_{ns})$, with $n=1,2,\ldots,4$,
following the $SU(3)_f$ amplitude relations in Table~\ref{tab0}.
Here, $n$ denotes the total number of strange and antistrange quarks in the final-state
charmed baryon pair ${\bf B}_c\bar{\bf B}'_c$.
For the $e$-type parameters $(e_{ns},\hat e_{ns})$, however, the counting includes not only the
strange and antistrange quarks in the final-state baryon pair but also the spectator $\bar s$ quark
in the initial $\bar B_s^0$ meson.
Since the spectator $\bar s$ quark in the initial $\bar B_s^0$ meson annihilates
in the $W$-exchange process and does not enter the final state,
its contribution to $SU(3)_f$ breaking is accounted for separately
by adding one to the strange-quark count.
These subscripts are subsequently used to parameterize the possible $SU(3)_f$-breaking
effects arising from the strange-quark mass.

For the internal $W$-emission topology, we introduce the subscript $ns$ for the $c'$-type parameters
and parameterize the corresponding $SU(3)_f$-breaking corrections as
\begin{eqnarray}\label{cp_breaking}
(c'_{ns},\bar c'_{ns},\bar c^{\prime\prime}_{ns},\hat c'_{ns})
=(1+n\delta_s)\times (c',\bar c',\bar c^{\prime\prime},\hat c')\,.
\end{eqnarray}
Taking into account the spin structures of the final-state ${\bf B}_c$ and $\bar{\bf B}'_c$,
the $W$-emission amplitudes for $B\to{\bf B}_c\bar{\bf B}'_c$ can be expressed as
\begin{eqnarray}\label{Mem}
{\cal M}_1&=&\frac{G_F}{\sqrt 2}\,\lambda_q \bar u_{{\bf B}_c}
(A_1+B_1\gamma_5)v_{\bar{\bf B}'_c}\,.
\end{eqnarray}
The amplitudes $A_1$ and $B_1$ are then expressed in terms of the $c'$-type parameters
$c'_{ns}$, $\bar c'_{ns}$, $\bar c^{\prime\prime}_{ns}$, and $\hat c'_{ns}$
according to the $SU(3)_f$ relations derived from Eq.~(\ref{su3amp})
and summarized in Table~\ref{tab0}, with $SU(3)_f$-breaking effects
incorporated through the $ns$ dependence of these parameters.
For example, the $W$-emission contributions to $A_1$ and $B_1$ for the decays
$\bar B^0\to\Omega_c^0\bar\Xi_c^0$, $\bar B^0\to\Xi_c^{*+}\bar\Lambda_c^-$, and
$B^-\to\Omega_c^0\bar\Xi_c^-$ follow the relative pattern
$-\bar c'_{3s}:\frac{\bar c'_{1s}}{\sqrt{2}}:-\bar c'_{3s}$.

For the $W$-exchange topology, the associated $SU(3)_f$ breaking can be evaluated differently.
Taking into account the spin structures of the final-state ${\bf B}_c$ and $\bar{\bf B}'_c$,
the $W$-exchange amplitudes for $B\to{\bf B}_c\bar{\bf B}'_c$
can be expressed as
\begin{eqnarray}\label{Mex}
{\cal M}_2&=&\frac{G_F}{\sqrt 2}\,\lambda_q
\bar u_{{\bf B}_c}(A_2+B_2\gamma_5)v_{\bar{\bf B}'_c}\,.
\end{eqnarray}
Similarly, $A_2$ and $B_2$ both satisfy the corresponding
$SU(3)_f$ relations among the $e$-type parameters $e_{(ns)}$ and $\hat e_{(ns)}$,
Through the factorization, the $W$-exchange amplitude
is derived as~\cite{Pham:1980dc,Bediaga:1991eu,Chen:2008pf}
\begin{eqnarray}\label{amp_ex}
{\cal M}_2
=\frac{G_F}{\sqrt 2}\lambda_q a_2
\langle{\bf B}_c\bar{\bf B}'_c|
(\bar cc)_{V-A}|0\rangle
\langle 0|(\bar qb)_{V-A}|B\rangle\,,
\end{eqnarray}
where $a_2=c^{\rm eff}_2+c^{\rm eff}_1/N_c^{\rm eff}$
is expressed in terms of the effective Wilson coefficients
$c_{1,2}^{\rm eff}$ and the effective color number
$N_c^{\rm eff}$.
The $B$-meson decay constant $f_B$ is defined through the matrix element
$\langle 0|(\bar q b)_{V-A}|B\rangle=-if_{B}q^\mu$, where $q^\mu=(p_{{\bf B}_c}+p_{\bar{\bf B}'_c})^\mu$
is the total four-momentum of the final-state charmed baryon pair.
The vacuum-to-charmed-baryon-pair matrix elements
are parameterized as~\cite{Geng:2005fh,Geng:2005wt,Geng:2007cw}
\begin{eqnarray}\label{ffs}
\langle\mathbf{B}_c\bar{\mathbf{B}}'_c|
(\bar cc)_V|0\rangle
&=&
\bar u_{{\bf B}_c}
\left[
f_1\gamma^\mu
+\frac{if_2}{m_{{\bf B}_c}+m_{\bar{\bf B}'_c}}
\sigma^{\mu\nu}q_\nu
+\frac{f_3}{m_{{\bf B}_c}+m_{\bar{\bf B}'_c}}
q^\mu
\right]v_{\bar{\bf B}'_c}\,,
\nonumber\\
\langle\mathbf{B}_c\bar{\mathbf{B}}'_c|
(\bar cc)_A|0\rangle
&=&
\bar u_{{\bf B}_c}
\left[
g_1\gamma^\mu
+\frac{ig_2}{m_{{\bf B}_c}+m_{\bar{\bf B}'_c}}
\sigma^{\mu\nu}q_\nu
+\frac{g_3}{m_{{\bf B}_c}+m_{\bar{\bf B}'_c}}
q^\mu
\right]\gamma_5 v_{\bar{\bf B}'_c}\,,
\end{eqnarray}
where $f_i$ and $g_i$ ($i=1,2,3$) denote the
timelike baryonic form factors, collectively
represented by $F_{{\bf B}_c\bar{\bf B}'_c}$.
%

Substituting Eq.~(\ref{ffs}) into the factorized amplitude in Eq.~(\ref{amp_ex}),
as performed in Ref.~\cite{Hsiao:2019wyd}, we obtain
$A_2=a_2 f_B m_-[f_1+m_B^2/(m_+ m_-)f_3]$ and
$B_2=-a_2 f_B m_+[g_1+(m_B^2/m_+^2) g_3]$,
where $m_\pm=m_{{\bf B}_c}\pm m_{\bar{\bf B}'_c}$.
The tensor form factors $f_2$ and $g_2$ do not contribute owing to the identity
$q_\mu\sigma^{\mu\nu}q_\nu=0$.
For the $W$-exchange processes considered here, the final-state charmed baryon and antibaryon
form a particle-antiparticle pair, implying $m_-=0$.
Furthermore, the contribution from $g_3$ can be neglected owing to its relatively small
magnitude in model calculations. Consequently, the amplitudes $A_2$ and
$B_2$ in Eq.~(\ref{Mex}) reduce to
\begin{eqnarray}\label{ABreduced}
A_2=0\,,\qquad B_2=-a_2 f_B m_+g_1\,.
\end{eqnarray}
The $SU(3)_f$-breaking effects in the $W$-exchange topology
are thus incorporated into the amplitude $B_2$ through Eq.~(\ref{ABreduced}).
For the decays
$\bar B_s^0\to\Lambda_c^+\bar\Lambda_c^-$,
$\bar B^0\to\Xi_c^{0(+)}\bar\Xi_c^{0(-)}$,
and $\bar B_s^0\to\Xi_c^{0(+)}\bar\Xi_c^{0(-)}$,
the corresponding $e$-type parameters are related to
the reference parameters $e$ and $\hat e$ by
\begin{eqnarray}\label{e_term_breaking}
&&
e_{1s}=\frac{f_{B_s}}{f_B}e\,,\;
e_{2s}=\frac{m_{\Xi_c}F_{\Xi_c\bar\Xi_c}}{m_{\Lambda_c}F_{\Lambda_c\bar\Lambda_c}}e\,,\;
e_{3s}=\frac{f_{B_s}}{f_B}\frac{m_{\Xi_c}F_{\Xi_c\bar\Xi_c}}
{m_{\Lambda_c}F_{\Lambda_c\bar\Lambda_c}}e\,,\nonumber\\
&&
\hat e_{1s}=\frac{f_{B_s}}{f_B}\hat e\,,\;
\hat e_{2s}=\frac{m_{\Xi_c^*}F_{\Xi_c^*\bar\Xi_c^*}}{m_{\Sigma_c}F_{\Sigma_c\bar\Sigma_c}}\hat e\,,\;
\hat e_{3s}=\frac{f_{B_s}}{f_B}\frac{m_{\Xi_c^*}F_{\Xi_c^*\bar\Xi_c^*}}
{m_{\Sigma_c}F_{\Sigma_c\bar\Sigma_c}}\hat e\,,
\end{eqnarray}
where the corrections arise from the differences in the $B$-meson decay constants,
charmed-baryon masses, and vacuum-to-baryon-pair form factors.

The total decay amplitude is obtained by coherently
combining the internal $W$-emission and $W$-exchange
contributions in Eqs.~(\ref{Mem}) and (\ref{Mex}), respectively,
such that ${\cal M}={\cal M}_1+{\cal M}_2$.
Using the standard two-body decay formula~\cite{pdg},
we obtain the branching fraction
\begin{eqnarray}\label{BT}
{\cal B}(B\to{\bf B}_c\bar{\bf B}'_c)&=&
\frac{G_F^2\tau_B|\vec p_{\rm cm}||\lambda_q|^2}{8\pi m_B^2}
\bigg[|A_1|^2(m_B^2-m_+^2)+|B_1+B_2|^2(m_B^2-m_-^2)\bigg]\,,
\end{eqnarray}
where $m_\pm\equiv m_{{\bf B}_c}\pm m_{\bar{\bf B}'_c}$, and
$|\vec p_{\rm cm}|=[(m_B^2-m_+^2)(m_B^2-m_-^2)]^{1/2}/(2m_B)$
denotes the magnitude of the three-momentum of the charmed baryon ${\bf B}_c$ in the
$B$-meson rest frame, while $\tau_B$ is the $B$-meson lifetime.
By fitting the calculated branching fractions
to the available experimental measurements
and employing the $SU(3)_f$ relations in Table~\ref{tab0}
to connect the different decay channels,
we constrain the magnitudes of the amplitudes
$A_1$, $B_1$, and $B_2$ and predict the
branching fractions of the related decays.

To constrain the amplitudes $A_1$, $B_1$, and $B_2$
for the $B\to{\bf B}_{\bar 3c}\bar{\bf B}'_{\bar 3c}$
decays, we establish the following relations:
\begin{eqnarray}\label{relation1}
A_1^{(0)}&\equiv&A_1(\bar B^0\to\Lambda_c^+\bar\Lambda_c^-)
=\frac{c'}{c'_{1s}}\left[A_1(\bar B^0\to\Xi_c^+\bar\Lambda_c^-),-A_1(B^-\to\Xi_c^0\bar\Lambda_c^-)\right]\,,
\nonumber\\
B_1^{(0)}&\equiv&B_1(\bar B^0\to\Lambda_c^+\bar\Lambda_c^-)
=\frac{c'}{c'_{1s}}\left[B_1(\bar B^0\to\Xi_c^+\bar\Lambda_c^-),-B_1(B^-\to\Xi_c^0\bar\Lambda_c^-)\right]\,,
\nonumber\\
B_2^{(0)}&\equiv&B_2(\bar B^0\to\Lambda_c^+\bar\Lambda_c^-)
=\frac{e}{e_{1s}}B_2(\bar B_s^0\to\Lambda_c^+\bar\Lambda_c^-)\,.
\end{eqnarray}
Here, the superscript $(0)$ in $A_1^{(0)}$, $B_1^{(0)}$, and $B_2^{(0)}$
denotes the reference amplitudes associated with
the $\bar B^0\to\Lambda_c^+\bar\Lambda_c^-$ decay,
which contains no strange or antistrange quarks in either the initial or final state.
The ratios $c'/c'_{1s}$ and $e/e_{1s}$ incorporate the corresponding $SU(3)_f$-breaking corrections.
Using the relations in Eq.~(\ref{relation1}), together with the measured branching fractions
of $\bar B^0\to\Xi_c^+\bar\Lambda_c^-$, $B^-\to\Xi_c^0\bar\Lambda_c^-$,
$\bar B^0\to\Lambda_c^+\bar\Lambda_c^-$, and $\bar B_s^0\to\Lambda_c^+\bar\Lambda_c^-$,
we can constrain the reference amplitudes $A_1^{(0)}$, $B_1^{(0)}$, and $B_2^{(0)}$.

For the
$B\to{\bf B}_{6c}\bar{\bf B}'_{\bar 3c}
+{\bf B}_{\bar 3c}\bar{\bf B}'_{6c}$
decays, we define the reference amplitudes
$\bar A_1^{(0)}$ and $\bar B_1^{(0)}$ as
\begin{eqnarray}\label{3c6c}
\bar A_1^{(0)}&\equiv&\bar A_1(\bar B^0\to\Sigma_c^+\bar\Lambda_c^-)
=-\frac{\bar c'}{\bar c^{\prime\prime}}\bar A_1(\bar B^0\to\Lambda_c^+\bar\Sigma_c^-)\,,
\nonumber\\
\bar B_1^{(0)}&\equiv&\bar B_1(\bar B^0\to\Sigma_c^+\bar\Lambda_c^-)
=-\frac{\bar c'}{\bar c^{\prime\prime}}\bar B_1(\bar B^0\to\Lambda_c^+\bar\Sigma_c^-)\,.
\end{eqnarray}
Both $B\to{\bf B}_{6c}\bar{\bf B}'_{\bar 3c}$ and $B\to{\bf B}_{\bar 3c}\bar{\bf B}'_{6c}$
decays proceed through the same internal $W$-emission topology depicted in Fig.~\ref{fig1}(a).
The two $W$-emission topological counterparts are related
by interchanging the sextet and antitriplet representations
between the final-state baryon and antibaryon, suggesting a similarity
in their underlying decay amplitudes. Motivated by this topological similarity,
we assume $\bar c'/\bar c^{\prime\prime}=1$ in Eq.~(\ref{3c6c}), allowing both topological counterparts
to be described by the same reference amplitudes $\bar A_1^{(0)}$ and $\bar B_1^{(0)}$.
Furthermore, the $SU(3)_f$ relations allow us to connect these reference amplitudes
to experimentally measured decay channels, yielding
\begin{eqnarray}\label{relation2}
\bar A_1^{(0)}&=&-\frac{\bar c'}{\bar c'_{1s}}\left[
\bar A_1(B^-\to\Xi_c^{*0}\bar\Lambda_c^-),\frac{1}{\sqrt{2}}\bar A_1(B^-\to\Xi_c^+\bar\Sigma_c^{--}),
\frac{1}{\sqrt{2}}\bar A_1(\bar B^0\to\Xi_c^0\bar\Sigma_c^0)\right]\,,\nonumber\\
\bar B_1^{(0)}&=&-\frac{\bar c'}{\bar c'_{1s}}\left[
\bar B_1(B^-\to\Xi_c^{*0}\bar\Lambda_c^-),\frac{1}{\sqrt{2}}\bar B_1(B^-\to\Xi_c^+\bar\Sigma_c^{--}),
\frac{1}{\sqrt{2}}\bar B_1(\bar B^0\to\Xi_c^0\bar\Sigma_c^0)\right]\,.
\end{eqnarray}
These relations provide constraints on $\bar A_1^{(0)}$ and $\bar B_1^{(0)}$
through the measured branching fractions of $B^-\to\Xi_c^{*0}\bar\Lambda_c^-$,
$B^-\to\Xi_c^+\bar\Sigma_c^{--}$, and $\bar B^0\to\Xi_c^0\bar\Sigma_c^0$,
with the $SU(3)_f$-breaking corrections
incorporated through the ratio $\bar c'/\bar c'_{1s}$.

Analogous to the
$B\to{\bf B}_{\bar 3c}\bar{\bf B}'_{\bar 3c}$
decays, we define the reference amplitudes
$\hat A_1^{(0)}$, $\hat B_1^{(0)}$, and
$\hat B_2^{(0)}$ for the $B\to{\bf B}_{6c}\bar{\bf B}'_{6c}$
decays through the relations
\begin{eqnarray}\label{relation3}
\hat A_1^{(0)}&\equiv&\hat A_1(B^-\to\Sigma_c^{+(0)}\bar\Sigma_c^{--(-)})
=\frac{\hat c'}{\hat c'_{1s}}\left[\hat A_1(B^-\to\Xi_c^{*+}\bar\Sigma_c^{--}),
\hat A_1(\bar B^0\to\Xi_c^{*0}\bar\Sigma_c^0)\right]\,,\nonumber\\
\hat B_1^{(0)}&\equiv&\hat B_1(B^-\to\Sigma_c^{+(0)}\bar\Sigma_c^{--(-)})
=\frac{\hat c'}{\hat c'_{1s}}\left[\hat B_1(B^-\to\Xi_c^{*+}\bar\Sigma_c^{--}),
\hat B_1(\bar B^0\to\Xi_c^{*0}\bar\Sigma_c^0)\right]\,,\nonumber\\
\hat B_2^{(0)}&\equiv&\hat B_2(\bar B^0\to\Sigma_c^{++}\bar\Sigma_c^{--})\,.
\end{eqnarray}
The reference amplitudes $\hat A_1^{(0)}$ and $\hat B_1^{(0)}$ can be constrained
using the measured branching fractions of $B^-\to\Xi_c^{*+}\bar\Sigma_c^{--}$
and $\bar B^0\to\Xi_c^{*0}\bar\Sigma_c^0$, together with the corresponding
$SU(3)_f$ relations. In contrast, no experimental branching-fraction
measurements are currently available to directly constrain the $W$-exchange amplitude
$\hat B_2^{(0)}$. We therefore estimate $\hat B_2^{(0)}$ using the factorization result given in
Eq.~(\ref{ABreduced}).

\section{Numerical analysis}
In the numerical analysis, we adopt the CKM matrix elements
in the Wolfenstein parameterization and the $B$-meson
decay constants from the PDG~\cite{pdg}, given by
\begin{eqnarray}\label{VijfB}
&&
(V_{cb},V_{cs},V_{ud},V_{us},V_{cd})
=
(A\lambda^2,1-\lambda^2/2,1-\lambda^2/2,
\lambda,-\lambda)\,,
\nonumber\\
&&
(f_B,f_{B_s})=(0.19,0.23)~{\rm GeV}\,,
\end{eqnarray}
with $(\lambda,A)=(0.225,0.826)$.
To evaluate the baryonic transition form factors,
we employ the light-front quark model
(LFQM)~\cite{Wang:2024mjw,Hsiao:2021mlp,Hsiao:2020gtc}.
The momentum-transfer dependence of the form factors
$F_{{\bf B}_c\bar{\bf B}'_c}(q^2)$
is parameterized as~\cite{Hsiao:2019wyd}
\begin{eqnarray}\label{FFparam}
F(q^2)
=
\frac{F(0)}
{1+a(q^2/m_{\rm pole}^2)
+b(q^2/m_{\rm pole}^2)^2
+c(q^2/m_{\rm pole}^2)^3}\,,
\end{eqnarray}
where $F(0)$ denotes the form factor at
zero momentum transfer ($q^2=0$),
$m_{\rm pole}=5.6$~GeV is the pole mass,
and $a$, $b$, and $c$ are shape parameters
characterizing the $q^2$ dependence.
For the antitriplet charmed-baryon pairs,
the resulting form-factor parameters are given by
\begin{eqnarray}\label{g1a}
&&
(g_1(0),a,b,c)=(-1.60,-90.30,238.70,-143.07)
\quad\text{for }0\to\Lambda_c^+\bar\Lambda_c^-\,,
\nonumber\\
&&
(g_1(0),a,b,c)=(-1.74,-148.96,354.07,-198.19)
\quad\text{for }0\to\Xi_c\bar\Xi_c\,.
\end{eqnarray}
Similarly, for the sextet charmed-baryon pairs,
we obtain
\begin{eqnarray}\label{g1b}
&&
(g_1(0),a,b,c)=(-1.87,-190.48,427.46,-229.63)
\quad\text{for }0\to\Xi_c^*\bar\Xi_c^*\,,
\nonumber\\
&&
(g_1(0),a,b,c)=(-1.72,-146.07,352.02,-199.68)
\quad\text{for }0\to\Sigma_c\bar\Sigma_c\,.
\end{eqnarray}

Following the $SU(3)_f$-breaking relation in Eq.~(\ref{cp_breaking}),
we parameterize the correction to the internal $W$-emission amplitude as
\begin{eqnarray}\label{2relations}
\frac{\hat c'_{2s}}{\hat c'}=1+2\delta_s=\frac{F_{\Xi_c^*\bar\Xi_c^*}}{F_{\Sigma_c\bar\Sigma_c}}\,,
\end{eqnarray}
where $F_{\Xi_c^*\bar\Xi_c^*}$ and $F_{\Sigma_c\bar\Sigma_c}$ correspond to
the form factors $g_1(q^2)$ for the vacuum-to-baryon-pair transitions
$0\to\Xi_c^*\bar\Xi_c^*$ and $0\to\Sigma_c\bar\Sigma_c$, respectively,
evaluated at $q^2=m_B^2$ using the parameterization in Eq.~(\ref{g1a}).
Using this relation, together with the $SU(3)_f$-breaking corrections to the
$W$-exchange amplitudes in Eq.~(\ref{e_term_breaking}), we obtain
\begin{eqnarray}\label{breaking_values}
&&
\delta_s=0.11\,,\nonumber\\
&&
(e_{1s},e_{2s},e_{3s})=(1.21,1.23,1.49)e\,,\nonumber\\
&&
(\hat e_{1s},\hat e_{2s},\hat e_{3s})=(1.21,1.20,1.45)\hat e\,.
\end{eqnarray}
These results quantify the $SU(3)_f$-breaking corrections incorporated into the
internal $W$-emission and $W$-exchange amplitudes.

We determine the reference amplitudes $A_1^{(0)}$, $B_1^{(0)}$, and $B_2^{(0)}$
by equating the theoretical branching fractions of the $B\to{\bf B}_{\bar 3c}\bar{\bf B}'_{\bar 3c}$
decays to their corresponding experimental values. The decay channels used in this determination are
$\bar B^0\to\Xi_c^+\bar\Lambda_c^-$, $B^-\to\Xi_c^0\bar\Lambda_c^-$,
$\bar B_s^0\to\Lambda_c^+\bar\Lambda_c^-$, and $\bar B^0\to\Lambda_c^+\bar\Lambda_c^-$.
Similarly, for the $B\to{\bf B}_{6c}\bar{\bf B}'_{\bar 3c}+{\bf B}_{\bar 3c}\bar{\bf B}'_{6c}$ decays,
we determine the reference amplitudes $\bar A_1^{(0)}$ and $\bar B_1^{(0)}$
by relating the theoretical branching fractions of $B^-\to\Xi_c^{*0}\bar\Lambda_c^-$,
$B^-\to\Xi_c^+\bar\Sigma_c^{--}$, and $\bar B^0\to\Xi_c^0\bar\Sigma_c^0$
to their experimental values through the amplitude relations in Eq.~(\ref{relation2}).
Since the current experimental data are not sufficiently precise to reliably determine
$\bar A_1^{(0)}$ and $\bar B_1^{(0)}$ separately, we assume $\bar A_1^{(0)}=\bar B_1^{(0)}$
to reduce the uncertainties in their determination.

For the $B\to{\bf B}_{6c}\bar{\bf B}'_{6c}$ decays, the reference amplitudes $\hat A_1^{(0)}$ and
$\hat B_1^{(0)}$ in Eq.~(\ref{relation3}) are determined using the measured branching fractions
of $B^-\to\Xi_c^{*+}\bar\Sigma_c^{--}$ and $\bar B^0\to\Xi_c^{*0}\bar\Sigma_c^0$,
as listed in Table~\ref{tab1}. Similarly, the assumption of $\hat A_1^{(0)}=\hat B_1^{(0)}$
is also applied due to that the current data are unable to accurately determine
$\hat A_1^{(0)}$ and $\hat B_1^{(0)}$ separately.
Although no experimental measurements are currently
available to directly constrain the $W$-exchange amplitude $\hat B_2^{(0)}$, it can be estimated
within the factorization framework. By relating the previously determined
$B_2^{(0)}$ to the factorizable expression $B_2=-a_2 f_B m_+g_1$ in Eq.~(\ref{ABreduced}),
with $f_B$ and $g_1$ given in Eqs.~(\ref{VijfB}) and (\ref{g1a}), respectively,
we obtain
\begin{equation}\label{a2value}
a_2=0.21\pm0.03\,.
\end{equation}
Interestingly, based on $a_2=c^{\rm eff}_2+c^{\rm eff}_1/N_c^{\rm eff}$ in Eq.~(\ref{amp_ex}),
with $(c^{\rm eff}_1,c^{\rm eff}_2)=(1.168,-0.365)$~\cite{Ali:1998eb,Hsiao:2017tif,Hsiao:2026xzq},
the extraction corresponds to the effective color number $N_c^{\rm eff}\simeq 2$,
which is shifted from $N_c=3$. In the generalized factorization approach~\cite{Ali:1998eb},
$N_c^{\rm eff}\simeq 2$ is commonly adopted to account phenomenologically
for nonfactorizable QCD corrections~\cite{Hsiao:2015txa,Hsiao:2015cda}.
Using the extracted value of $a_2$, we estimate the $W$-exchange amplitude
$\hat B_2^{(0)}$ in Eq.~(\ref{relation3}) within the same factorization framework,
with the required inputs $f_B$ and $g_1$ taken from Eqs.~(\ref{VijfB}) and (\ref{g1b}), respectively.
The resulting reference amplitudes are summarized as
\begin{eqnarray}\label{pinput}
&&
A_1^{(0)}=(0.000\pm0.106)~{\rm GeV}^3\,,\quad
B_1^{(0)}=(0.130\pm0.012)~{\rm GeV}^3\,,\nonumber\\
&&
B_2^{(0)}=(0.036\pm0.005)e^{i(180.0\pm 0.1)^\circ}~{\rm GeV}^3\,,
\nonumber\\
&&
\bar A_1^{(0)}=\bar B_1^{(0)}=(0.138\pm0.017)~{\rm GeV}^3\,,
\nonumber\\
&&
\hat A_1^{(0)}=\hat B_1^{(0)}=(0.343\pm0.056)~{\rm GeV}^3\,,\nonumber\\ 
&&
\hat B_2^{(0)}=(0.037\pm0.005)~{\rm GeV}^3\,.
\end{eqnarray}
Here, the relative strong phase between $\hat B_1^{(0)}$ and $\hat B_2^{(0)}$
is fixed at $180^\circ$, corresponding to maximal destructive interference between
the two amplitudes.
%
\begin{table}[t]
\caption{The $b\to c\bar c s$-induced $B\to{\bf B}_{\bar 3c} \bar{\bf B}'_{\bar 3c}$,
${\bf B}_{6c} \bar{\bf B}'_{\bar 3c}$+${\bf B}_{\bar 3c} \bar{\bf B}'_{6c}$, and
${\bf B}_{6c} \bar{\bf B}'_{6c}$ decays.}\label{tab1}
{
\scriptsize
\begin{tabular}{|lccc|}
\hline
decay channel
&${\cal B}\times 10^4$~(This work)
&${\cal B}\times 10^4$~(Refs.~\cite{Chua:2026awd,Chua:2026hpc})
&${\cal B}\times 10^4$ (data)\\
\hline\hline
$\bar B^0\to \Xi_c^+\bar \Lambda_c^-$
&$4.92^{+1.13}_{-0.87}$
&$9.70^{+1.05+3.30}_{-0.99-2.70}$
&$11\pm 8$~\text{\cite{pdg}}\\
$B^-\to \Xi_c^0\bar \Lambda_c^-$
&$5.32^{+1.22}_{-0.94}$
&$9.51^{+2.17+3.36}_{-1.09-2.73}$
&$9.5\pm 2.3$~\text{\cite{pdg}}\\
%
%
$\bar B^0_s\to \Xi_c^{+(0)}\bar \Xi_c^{-(0)}$
&$2.40^{+0.98}_{-0.70}$
&$5.56^{+0.39+11.46}_{-0.40-\;\,5.22}$
&\\
$\bar B^0_s\to \Lambda_c^+\bar \Lambda_c^-$
&$0.55^{+0.16}_{-0.14}$
&$0.52^{+0.15+0.44}_{-0.09-0.27}$
&$0.50\pm 0.13\pm 0.05\pm 0.08$~\text{\cite{LHCb:2025ueu}}\\
\hline\hline
$\bar B^0\to \Omega_c^0\bar\Xi_c^{0}$
&$3.94^{+0.99}_{-0.87}$
&$3.35^{+9.25}_{-3.06}$
&\\
$\bar B^0\to \Xi_c^{*+}\bar\Lambda_c^-$
&$2.84^{+0.65}_{-0.58}$
&$3.15\pm 1.85$
&\\
$B^-\to \Omega_c^0\bar \Xi_c^{-}$
&$4.32^{+1.08}_{-0.96}$
&$3.66^{+10.10}_{-\;\,3.34}$
&\\
$B^-\to \Xi_c^{*0}\bar \Lambda_c^-$
&$3.08^{+0.71}_{-0.63}$
&$3.40\pm 2.00$
&$3.4\pm 2.0\pm 0.4$~\cite{Belle:2019pze}\\
%
%
$\bar B^0_s\to \Xi_c^{*+(*0)}\bar \Xi_c^{-(0)}$
&$2.99^{+0.70}_{-0.62}$
&$2.81^{+7.75}_{-2.56}$
&\\
\hline
$B^-\to \Xi_c^{+}\bar \Sigma_c^{--}$
&$5.66^{+1.32}_{-1.17}$
&$5.38\pm 1.24$
&$5.74\pm 1.11\pm 0.42^{+2.47}_{-1.53}$~\cite{Belle:2025nup}\\
$B^-\to \Xi_c^{0}\bar \Sigma_c^-$
&$2.83^{+0.66}_{-0.58}$
&$2.68^{+0.62}_{-0.62}$
&\\
$\bar B^0\to \Xi_c^{0}\bar \Sigma_c^{0}$
&$5.21^{+1.22}_{-1.07}$
&$4.96\pm 1.14$
&$4.83\pm 1.12\pm 0.37^{+0.72}_{-0.60}$~\cite{Belle:2025nup}\\
$\bar B^0\to \Xi_c^{+}\bar \Sigma_c^{-}$
&$2.62^{+0.61}_{-0.54}$
&$2.49\pm 0.57$
&\\
$\bar B^0_s\to \Xi_c^{+(0)}\bar \Xi_c^{*-(*0)}$
&$2.99^{+0.70}_{-0.62}$
&$2.38^{+4.56}_{-1.99}$
&\\
\hline\hline
$B^-\to \Xi_c^{*+}\bar \Sigma_c^{--}$
&$14.10^{+4.58}_{-3.89}$
&$14.87^{+4.09}_{-3.80}$
&$16.8\pm 3.1\pm 1.2^{+14.9}_{-\;\,5.4}$~\cite{Belle-II:2026ynf}\\
$B^-\to \Xi_c^{*0}\bar \Sigma_c^{-}$
&$7.06^{+2.29}_{-1.95}$
&$7.45^{+2.05}_{-1.90}$
&\\
$B^-\to \Omega_c^{0}\bar \Xi_c^{*-}$
&$2.88^{+1.02}_{-0.86}$
&$2.33^{+5.91}_{-2.13}$
&\\
$\bar B^0\to \Xi_c^{*+}\bar\Sigma_c^{-}$
&$6.53^{+2.12}_{-1.80}$
&$6.91^{+1.90}_{-1.77}$
&\\
$\bar B^0\to \Xi_c^{*0}\bar \Sigma_c^{0}$
&$13.00^{+4.23}_{-3.59}$
&$13.77^{+3.79}_{-3.52}$
&$12.8\pm 3.2\pm 1.0^{+3.0}_{-2.1}$~\cite{Belle-II:2026ynf}\\
$\bar B^0\to \Omega_c^{0}\bar \Xi_c^{*0}$
&$2.60^{+0.91}_{-0.78}$
&$2.10^{+5.34}_{-1.93}$
&\\
$\bar B^0_s\to \Sigma_c^{(++,+,0)}\bar \Sigma_c^{(--,-,0)}$
&$0.45^{+0.13}_{-0.11}$
&
&\\
$\bar B^0_s\to \Xi_c^{*+(*0)}\bar \Xi_c^{*-(*0)}$
&$4.23^{+1.85}_{-1.50}$
&
&\\
%
\hline
\end{tabular}}
\end{table}
%
Using the reference amplitudes in Eq.~(\ref{pinput}), together with the $SU(3)_f$ relations
in Table~\ref{tab0}, we calculate the branching fractions of the
$B\to{\bf B}_{\bar 3c}\bar{\bf B}'_{\bar 3c}$, $B\to{\bf B}_{6c}\bar{\bf B}'_{\bar 3c}
+{\bf B}_{\bar 3c}\bar{\bf B}'_{6c}$, and $B\to{\bf B}_{6c}\bar{\bf B}'_{6c}$ decays.
The resulting predictions are presented in Tables~\ref{tab1} and \ref{tab2}.

%
\begin{table}[t]
\caption{The $b\to c\bar c d$-induced $B\to{\bf B}_{\bar 3c} \bar{\bf B}'_{\bar 3c}$,
${\bf B}_{6c} \bar{\bf B}'_{\bar 3c}$+${\bf B}_{\bar 3c} \bar{\bf B}'_{6c}$, and
${\bf B}_{6c} \bar{\bf B}'_{6c}$ decays.}\label{tab2}
{
\scriptsize
\begin{tabular}{|lccc|}
\hline
decay channel
&${\cal B}\times 10^5$~(This work)
&${\cal B}\times 10^5$~(Refs.~\cite{Chua:2026awd,Chua:2026hpc})
&${\cal B}\times 10^5$ (data)
\\
\hline\hline
$\bar B^0\to \Xi_c^0\bar \Xi_c^0$
&$1.34^{+0.45}_{-0.35}$
&$0.71\pm0.00^{+2.54}_{-0.71}$
&\\
$\bar B^0\to \Xi_c^+\bar \Xi_c^-$
&$0.20^{+0.06}_{-0.05}$
&$0.45^{+11.71+0.55}_{-\;\,0.09-0.29}$
&\\
$\bar B^0\to \Lambda_c^+\bar \Lambda_c^-$
&$1.28^{+0.55}_{-0.33}$
&$1.01^{+0.32+0.41}_{-0.17-0.29}$
&$1.01^{+0.27}_{-0.28}\pm 0.08\pm 0.15$~\text{\cite{LHCb:2025ueu}}\\
$B^-\to \Xi_c^0\bar \Xi_c^-$
&$2.80^{+0.59}_{-0.49}$
&$14.5^{+255.3+45.2}_{-\;\,12.5-10.8}$
&\\
$\bar B^0_s\to \Lambda_c^+\bar \Xi_c^-$
&$2.85^{+0.69}_{-0.50}$
&$3.04^{+18.49+3.04}_{-\;\,0.56-1.87}$
&\\
\hline\hline
$\bar B^0\to \Xi_c^{*0}\bar \Xi_c^0$
&$1.30^{+0.32}_{-0.28}$
&$1.3^{+7.4}_{-1.1}$
&\\
$\bar B^0\to \Sigma_c^+\bar \Lambda_c^-$
&$1.45^{+0.32}_{-0.29}$
&$1.9^{+5.3}_{-1.5}$
&\\
%
%
$B^-\to \Xi_c^{*0}\bar \Xi_c^-$
&$1.42^{+0.34}_{-0.30}$
&$1.4^{+8.0}_{-1.2}$
&\\
$B^-\to \Sigma_c^{0}\bar \Lambda_c^-$
&$3.14^{+0.70}_{-0.62}$
&$4.1^{+11.4}_{-\;\,3.2}$
&\\
$\bar B^0_s\to \Sigma_c^0\bar \Xi_c^0$
&$3.19^{+0.73}_{-0.65}$
&$3.5^{+20.5}_{-\;\,3.2}$
&\\
$\bar B^0_s\to \Sigma_c^+\bar \Xi_c^-$
&$1.61^{+0.37}_{-0.32}$
&$1.8^{+10.3}_{-\;\,1.6}$
&\\
\hline
$B^-\to \Lambda_c^+\bar\Sigma_c^{--}$
&$3.14^{+0.70}_{-0.62}$
&$3.5^{+6.7}_{-2.0}$
&\\
$B^-\to \Xi_c^{0}\bar \Xi_c^{*-}$
&$1.41^{+0.34}_{-0.30}$
&$1.2^{+5.0}_{-1.0}$
&\\
$\bar B^0\to \Lambda_c^+\bar\Sigma_c^{-}$
&$1.45^{+0.32}_{-0.29}$
&$1.6^{+3.1}_{-0.9}$
&\\
$\bar B^0\to \Xi_c^0\bar\Xi_c^{*0}$
&$1.30^{+0.32}_{-0.28}$
&$1.1^{+4.6}_{-0.9}$
&\\
$\bar B^0_s\to \Lambda_c^+\bar \Xi_c^{*-}$
&$1.72^{+0.39}_{-0.34}$
&$1.6^{+6.8}_{-1.3}$
&\\
$\bar B^0_s\to \Xi_c^0\bar \Omega_c^{0}$
&$2.89^{+0.71}_{-0.62}$
&$2.0^{+15.0}_{-\;\,1.9}$
&\\
\hline\hline
$B^-\to \Sigma_c^{+(0)}\bar \Sigma_c^{--(-)}$
&$7.76^{+2.43}_{-2.07}$
&$9.7^{+24.6}_{-\;\,6.0}$
&\\
$B^-\to \Xi_c^{*0}\bar \Xi_c^{*-}$
&$3.08^{+1.04}_{-0.88}$
&$2.8^{+7.1}_{-1.7}$
&\\
$\bar B^0\to \Sigma_c^{++}\bar \Sigma_c^{--}$
&$0.15\pm 0.04$
&
&\\
$\bar B^0\to \Sigma_c^{+}\bar \Sigma_c^{-}$
&$2.37^{+0.92}_{-0.75}$
&
&\\
$\bar B^0\to \Sigma_c^{0}\bar \Sigma_c^{0}$
&$11.73^{+4.06}_{-3.39}$
&
&\\
$\bar B^0\to \Xi_c^{*+}\bar \Xi_c^{*-}$
&$0.12^{+0.04}_{-0.03}$
&
&\\
$\bar B^0\to \Xi_c^{*0}\bar \Xi_c^{*0}$
&$1.81^{+0.78}_{-0.64}$
&
&\\
%
%
$\bar B^0_s\to \Sigma_c^+\bar \Xi_c^{*-}$
&$4.18^{+1.33}_{-1.13}$
&$4.3^{+10.9}_{-\;\,2.7}$
&\\
$\bar B^0_s\to \Sigma_c^0\bar \Xi_c^{*0}$
&$8.34^{+2.65}_{-2.25}$
&$8.5^{+50.9}_{-\;\,7.4}$
&\\
$\bar B^0_s\to \Xi_c^{*0}\bar \Omega_c^{0}$
&$5.89^{+2.01}_{-1.71}$
&$4.6^{+27.2}_{-\;\,3.9}$
&\\
\hline
\end{tabular}}
\end{table}

\section{Discussion and Conclusion}
We investigate doubly charmful two-body baryonic $B$ decays, $B\to{\bf B}_c\bar{\bf B}'_c$,
classified according to the charmed-baryon representations as
${\bf B}_{\bar 3c}\bar{\bf B}'_{\bar 3c}$, ${\bf B}_{6c}\bar{\bf B}'_{\bar 3c}
+{\bf B}_{\bar 3c}\bar{\bf B}'_{6c}$, and ${\bf B}_{6c}\bar{\bf B}'_{6c}$.
Within each class, the decay amplitudes of different channels
are related by $SU(3)_f$ flavor symmetry, as summarized in Table~\ref{tab0},
with the corresponding symmetry-breaking effects taken into account.
We provide a unified description of the measured branching fractions
in terms of the amplitudes $(A_1,B_1)$ and $(A_2,B_2)$,
defined in Eqs.~(\ref{Mem}) and (\ref{Mex}), respectively,
which correspond to the internal $W$-emission and $W$-exchange topologies.

For the $B\to{\bf B}_{\bar 3c}\bar{\bf B}'_{\bar 3c}$ decays,
the pure $W$-exchange decay $\bar B_s^0\to\Lambda_c^+\bar\Lambda_c^-$
has been observed with a nonzero branching fraction
${\cal B}_{\rm expt}(\bar B_s^0\to\Lambda_c^+\bar\Lambda_c^-)=(0.50\pm 0.16)\times 10^{-4}$,
improving upon the previous upper limit of $0.99\times10^{-4}$, which
indicates a non-negligible $W$-exchange contribution.
Within the adopted factorization framework, we obtain $A_2^{(0)}=0$,
as shown in Eq.~(\ref{ABreduced}), leaving $B_2^{(0)}$ as the sole $W$-exchange amplitude.
Consequently, a nonzero value of $B_2^{(0)}$ is required to account for
${\cal B}_{\rm expt}(\bar B_s^0\to\Lambda_c^+\bar\Lambda_c^-)$, as given in Eq.~(\ref{pinput}).

The amplitudes $A_1^{(0)}$ and $B_1^{(0)}$ contribute to the $W$-emission-dominated decays
$\bar B^0\to\Xi_c^+\bar\Lambda_c^-$ and $B^-\to\Xi_c^0\bar\Lambda_c^-$.
According to the branching-fraction formula in Eq.~(\ref{BT}), even when $|A_1|^2\simeq |B_1|^2$,
the $|A_1|^2$ contribution is kinematically suppressed relative to the $|B_1|^2$ contribution
by the factor $(m_B^2-m_+^2)/(m_B^2-m_-^2)\simeq 0.2$.
This kinematic suppression favors the dominance of $B_1^{(0)}$ in accounting for
the measured branching fractions ${\cal B}_{\rm expt}(\bar B^0\to\Xi_c^+\bar\Lambda_c^-)$
and ${\cal B}_{\rm expt}(B^-\to\Xi_c^0\bar\Lambda_c^-)$.

The decay $\bar B^0\to\Lambda_c^+\bar\Lambda_c^-$
receives contributions from both the internal $W$-emission
and $W$-exchange topologies, allowing for their interference.
The branching fraction has recently been measured to be
${\cal B}_{\rm expt}(\bar B^0\to\Lambda_c^+\bar\Lambda_c^-)
=(1.01\pm0.33)\times10^{-5}$,
improving upon the previous upper limit of $1.6\times10^{-5}$.
To account for the measured branching fraction, we find that $B_1^{(0)}$
must interfere destructively with the nonzero $B_2^{(0)}$, leaving little room
for an additional contribution from $A_1^{(0)}$,
whose corresponding interference term vanishes because $A_2^{(0)}=0$.
Consequently, to simultaneously accommodate the measured
branching fractions of $\bar B^0\to\Xi_c^+\bar\Lambda_c^-$,
$B^-\to\Xi_c^0\bar\Lambda_c^-$, and $\bar B^0\to\Lambda_c^+\bar\Lambda_c^-$
within our unified analysis, the preferred solution yields $A_1^{(0)}\simeq 0$.
Therefore, we conclude that, for $B\to{\bf B}_{\bar 3c}\bar{\bf B}'_{\bar 3c}$ decays,
the contributions from $A_1^{(0)}$ and $A_2^{(0)}$ are negligible and vanish, respectively,
whereas $B_1^{(0)}$ and $B_2^{(0)}$ dominate the $W$-emission and $W$-exchange amplitudes,
respectively, as shown in Eq.~(\ref{pinput}).

Using the reference amplitudes determined in Eq.~(\ref{pinput}),
we obtain the branching fractions
${\cal B}(\bar B_s^0\to\Lambda_c^+\bar\Lambda_c^-)=(0.55^{+0.16}_{-0.14})\times10^{-4}$ and
${\cal B}(\bar B^0\to\Lambda_c^+\bar\Lambda_c^-)=(1.28^{+0.55}_{-0.33})\times10^{-5}$,
in agreement with the experimental measurements. In particular, the branching fraction
${\cal B}(\bar B^0\to\Lambda_c^+\bar\Lambda_c^-)$ can be decomposed as
${\cal B}={\cal B}_{\rm em}+{\cal B}_{\rm ex}+{\cal B}_{\rm int}$, where
${\cal B}_{\rm em}=2.45\times10^{-5}$, ${\cal B}_{\rm ex}=0.19\times10^{-5}$,
and ${\cal B}_{\rm int}=-1.36\times10^{-5}$ represent the contributions from the internal
$W$-emission topology, the $W$-exchange topology, and their destructive interference, respectively.
On the other hand, the $W$-emission branching fractions,
\begin{eqnarray}\label{Wem_br}
&&
{\cal B}(\bar B^0\to\Xi_c^+\bar\Lambda_c^-)=(4.92^{+1.13}_{-0.87})\times 10^{-4}\,,\nonumber\\
&&
{\cal B}(B^-\to\Xi_c^0\bar\Lambda_c^-)=(5.32^{+1.22}_{-0.94})\times 10^{-4} \,,
\end{eqnarray}
are approximately half the corresponding experimental central values, as listed in Table~\ref{tab1}.
This discrepancy arises because the reference amplitude $B_1^{(0)}$ is strongly constrained
by the more precise measurements of ${\cal B}(\bar B^0\to\Lambda_c^+\bar\Lambda_c^-)$ and
${\cal B}(\bar B_s^0\to\Lambda_c^+\bar\Lambda_c^-)$, recently reported by the LHCb.
In the absence of sizable enhancements from
$SU(3)_f$ breaking, $B_1^{(0)}$ cannot be further increased
to reproduce the experimental central values of the two
$W$-emission-dominated channels without compromising
the agreement with these new measurements.

By contrast, another $SU(3)_f$ approach enhances the
branching fractions of these two decay channels in Eq.~(\ref{Wem_br})
to the level of $10^{-3}$ by introducing sizable $SU(3)_f$ symmetry-breaking effects
of approximately 35\%~\cite{Chua:2026awd,Chua:2026hpc}.
It is also interesting to note that the perturbative QCD approach predicts
${\cal B}(\bar B^0\to\Xi_c^+\bar\Lambda_c^-)
\simeq{\cal B}(B^-\to\Xi_c^0\bar\Lambda_c^-)\simeq 5\times10^{-4}$,
which can be further enhanced to approximately
$10\times10^{-4}$ by including subleading contributions
from the $B$-meson light-cone distribution amplitudes~\cite{Rui:2024xgc}.
In our analysis, however, we adopt the more moderate $SU(3)_f$ symmetry-breaking effects
estimated in Eq.~(\ref{breaking_values}), which introduce a correction of
at most approximately 10\% to the relevant $W$-emission amplitude $B_1^{(0)}$.
Consequently, the branching fractions ${\cal B}(\bar B^0\to\Xi_c^+\bar\Lambda_c^-)$
and ${\cal B}(B^-\to\Xi_c^0\bar\Lambda_c^-)$ in Eq.~(\ref{Wem_br}) already incorporate
an enhancement of approximately 20\% due to $SU(3)_f$ symmetry breaking.

Despite the apparent discrepancies between the theoretical and experimental central values,
we find that, when both theoretical and experimental uncertainties are taken into account,
the predicted branching fractions ${\cal B}(\bar B^0\to\Xi_c^+\bar\Lambda_c^-)$ and
${\cal B}(B^-\to\Xi_c^0\bar\Lambda_c^-)$ differ from the corresponding experimental measurements
by only $0.8\sigma$ and $1.6\sigma$, respectively, indicating reasonable agreement with the data.
Furthermore, several measured branching fractions of $B\to{\bf B}_c\bar{\bf B}'_c$ decays
involving the $\Xi_c$ baryon, such as
${\cal B}(\bar B^0\to\Xi_c^0\bar\Sigma_c^0)=(4.83^{+1.38}_{-1.32})\times10^{-4}$ and
${\cal B}(B^-\to\Xi_c^+\bar\Sigma_c^{--})=(5.74^{+2.74}_{-1.94})\times10^{-4}$~\cite{Belle:2025nup},
are also found to be at the level of $5\times10^{-4}$. These observations suggest that our predictions
in Eq.~(\ref{Wem_br}), although lower than the current experimental central values and some
other theoretical predictions, remain plausible and can be further tested by future measurements 
at Belle-II and LHCb.

A distinctive feature of the second class of decay channels,
$B\to{\bf B}_{6c}\bar{\bf B}'_{\bar 3c}$ and $B\to{\bf B}_{\bar 3c}\bar{\bf B}'_{6c}$,
is the absence of the $e$-type parameters associated with $W$-exchange contributions,
as follows from the $SU(3)_f$ relations in Eq.~(\ref{B3cB6c}).
Accordingly, we have $\bar A_2^{(0)}=\bar B_2^{(0)}=0$.
Motivated by the similarity of the $W$-emission topologies
for the anti-triplet-sextet mixing decay channels,
we assume $\bar c'=\bar c^{\prime\prime}$ in Eq.~(\ref{3c6c}),
allowing both sets of decay channels to be described
by a common set of parameters, $\bar A_1^{(0)}$ and $\bar B_1^{(0)}$.

In addition, the relation $\bar A_1^{(0)}=\bar B_1^{(0)}$
is introduced as a simplifying phenomenological assumption
to facilitate the parameter determination, given the sizable
uncertainties in the currently available experimental data.
Following the same argument as for the $B\to{\bf B}_{\bar 3c}\bar{\bf B}'_{\bar 3c}$ decays,
the contribution from $\bar A_1^{(0)}$ to the decay rates
is kinematically suppressed relative to that from $\bar B_1^{(0)}$
by a factor of $(m_B^2-m_+^2)/(m_B^2-m_-^2)\simeq 0.2$.
Hence, the assumption $\bar A_1^{(0)}=\bar B_1^{(0)}$
naturally leads to the dominance of the $\bar B_1^{(0)}$
contribution to the branching fractions of $B\to{\bf B}_{6c}\bar{\bf B}'_{\bar 3c}$
and $B\to{\bf B}_{\bar 3c}\bar{\bf B}'_{6c}$.

With the parameters $\bar A_1^{(0)}=\bar B_1^{(0)}$ determined in Eq.~(\ref{pinput})
and the $SU(3)_f$-breaking effects incorporated through Eq.~(\ref{breaking_values}),
we reproduce the branching fractions
${\cal B}(\bar B^0\to\Xi_c^0\bar\Sigma_c^0)=(5.21^{+1.22}_{-1.07})\times10^{-4}$,
${\cal B}(B^-\to\Xi_c^+\bar\Sigma_c^{--})=(5.66^{+1.32}_{-1.17})\times10^{-4}$, and
${\cal B}(B^-\to\Xi_c^{*0}\bar\Lambda_c^-)=(3.08^{+0.71}_{-0.63})\times10^{-4}$,
which, as expected, are consistent with the corresponding
experimental measurements and the results of another $SU(3)_f$ analysis
(see Tables~\ref{tab1} and \ref{tab2} for comparison).
Moreover, our unified analysis incorporates the measured
branching fractions of two $B\to{\bf B}_{\bar 3c}\bar{\bf B}'_{6c}$
channels, $\bar B^0\to\Xi_c^0\bar\Sigma_c^0$ and
$B^-\to\Xi_c^+\bar\Sigma_c^{--}$, together with that of the
$B\to{\bf B}_{6c}\bar{\bf B}'_{\bar 3c}$ channel $B^-\to\Xi_c^{*0}\bar\Lambda_c^-$.
By exploiting the similarity of their $W$-emission topologies
and adopting the simplifying relation
$\bar A_1^{(0)}=\bar B_1^{(0)}$, we obtain more stringent
constraints on the common parameters, leading to predictions
with relatively small uncertainties.

For the third class of the $B\to{\bf B}_{6c}\bar{\bf B}'_{6c}$ decays,
the recently measured branching fractions of $B^-\to\Xi_c^{*+}\bar\Sigma_c^{--}$ and
$\bar B^0\to\Xi_c^{*0}\bar\Sigma_c^0$, reported to be $(16.8^{+15.3}_{-\;\,6.3})\times10^{-4}$
and $(12.8^{+4.5}_{-4.0})\times10^{-4}$, respectively~\cite{Belle-II:2026ynf},
allow us to determine the $W$-emission parameters $\hat A_1^{(0)}$ and $\hat B_1^{(0)}$.
Following the same strategy as in the preceding analysis,
we impose the simplifying phenomenological relation $\hat A_1^{(0)}=\hat B_1^{(0)}$
to reduce the number of independent parameters.
In the absence of experimental data to constrain the $W$-exchange amplitudes
$\hat A_2^{(0)}$ and $\hat B_2^{(0)}$, we resort to the factorization approach, adopting
$\hat A_2^{(0)}=0$ and $\hat B_2^{(0)}=-a_2 f_B m_+ g_1$ as given in Eq.~(\ref{ABreduced}),
with the effective coefficient $a_2$, the decay constant $f_B$, and the
form factor $g_1$ taken from Eqs.~(\ref{a2value}), (\ref{VijfB}), and (\ref{g1b}), respectively.

Using the parameters in Eq.~(\ref{pinput}) as inputs, we reproduce the branching fractions
${\cal B}(B^-\to\Xi_c^{*+}\bar\Sigma_c^{--})=(14.10^{+4.58}_{-3.89})\times10^{-4}$ and
${\cal B}(\bar B^0\to\Xi_c^{*0}\bar\Sigma_c^0)=(13.00^{+4.23}_{-3.59})\times10^{-4}$,
in agreement with the corresponding experimental measurements.
Notably, these two channels exhibit the largest branching fractions
among the $W$-emission-dominated decay modes,
owing to the enhancement factor of $\sqrt{2}$ in their amplitudes,
as dictated by the $SU(3)_f$ relations in Table~\ref{tab0}.
In the absence of this enhancement factor, we predict
${\cal B}(B^-\to\Xi_c^{*0}\bar\Sigma_c^-)=(7.06^{+2.29}_{-1.95})\times10^{-4}$ and
${\cal B}(\bar B^0\to\Xi_c^{*+}\bar\Sigma_c^-)=(6.53^{+2.12}_{-1.80})\times10^{-4}$,
which are approximately half of the corresponding enhanced branching fractions.
On the other hand, although the $B^-\to\Omega_c^0\bar\Xi_c^{*-}$ and
$\bar B^0\to\Omega_c^0\bar\Xi_c^{*0}$ decays receive the same enhancement factor
in their amplitudes, their branching fractions are predicted to be
$(2.88^{+1.02}_{-0.86})\times10^{-4}$ and $(2.60^{+0.91}_{-0.78})\times10^{-4}$, respectively,
owing to the reduced phase space associated with the heavier $\Omega_c$ and $\Xi_c^*$ baryons.
In the extreme case, although the $\bar B_{(s)}^0\to\Omega_c^0\bar\Omega_c^0$ decays
are allowed by the $SU(3)_f$ relations, they are kinematically forbidden
since $m_{B_{(s)}}<2m_{\Omega_c}$.

For the $B\to{\bf B}_{6c}\bar{\bf B}'_{6c}$ decay channels
receiving contributions from both $W$-emission and
$W$-exchange topologies, we predict the branching fractions
\begin{eqnarray}
(b\to c\bar cs)\;\;&&{\cal B}_1(\bar B_s^0\to\Xi_c^{*+(*0)}\bar\Xi_c^{*-(*0)})
=(4.23^{+1.85}_{-1.50})\times10^{-4}\,,\nonumber\\
(b\to c\bar cd)\;\;&&{\cal B}_2(\bar B^0\to\Sigma_c^+\bar\Sigma_c^-)
=(2.37^{+0.92}_{-0.75})\times10^{-5}\,,\nonumber\\
(b\to c\bar cd)\;\;&&{\cal B}_3(\bar B^0\to\Sigma_c^0\bar\Sigma_c^0)
=(11.73^{+4.06}_{-3.39})\times10^{-5}\,,\nonumber\\
(b\to c\bar cd)\;\;&&{\cal B}_4(\bar B^0\to\Xi_c^{*0}\bar\Xi_c^{*0})
=(1.81^{+0.78}_{-0.64})\times10^{-5}\,,
\end{eqnarray}
with the corresponding amplitudes governed by the $SU(3)_f$ relations
$\lambda_{cs}(2\hat e_{3s}+\hat c'_{2s})/2$,
$\lambda_{cd}(2\hat e+\hat c')/2$, $\lambda_{cd}(\hat e+\hat c')$, and
$\lambda_{cd}(2\hat e_{2s}+\hat c'_{2s})/2$, respectively.
To quantify the interplay between the two topologies,
we decompose each branching fraction into the individual
$W$-emission and $W$-exchange contributions and their
interference term, such that ${\cal B}={\cal B}_{\rm em}+{\cal B}_{\rm ex}+{\cal B}_{\rm inf}$.
The corresponding numerical contributions are found to be
\begin{eqnarray}
&&
{\cal B}_1: ({\cal B}_{\rm em},{\cal B}_{\rm ex},{\cal B}_{\rm inf})
=(7.23,0.44,-3.44)\times10^{-4}\,,\nonumber\\
&&
{\cal B}_2: ({\cal B}_{\rm em},{\cal B}_{\rm ex},{\cal B}_{\rm inf})
=(3.59,0.15,-1.36)\times10^{-5}\,,\nonumber\\
&&
{\cal B}_3: ({\cal B}_{\rm em},{\cal B}_{\rm ex},{\cal B}_{\rm inf})
=(14.30,0.15,-2.72)\times10^{-5}\,,\nonumber\\
&&
{\cal B}_4: ({\cal B}_{\rm em},{\cal B}_{\rm ex},{\cal B}_{\rm inf})
=(2.84,0.12,-1.15)\times10^{-5}\,.
\end{eqnarray}
Similar to the interference pattern found in the $B\to{\bf B}_{\bar 3c}\bar{\bf B}'_{\bar 3c}$ decays,
the $W$-emission and $W$-exchange amplitudes interfere destructively
in these sextet--sextet channels.
Although the individual $W$-exchange contributions are relatively small,
their interference with the dominant $W$-emission amplitudes reduces
the branching fractions by approximately $18$--$42\%$ relative to the corresponding
$W$-emission-only predictions. In the absence of $W$-exchange contributions,
one would instead expect ${\cal B}\simeq{\cal B}_{\rm em}$.
With or without the $W$-exchange contribution,
${\cal B}(\bar B^0\to\Sigma_c^0\bar\Sigma_c^0)$
is predicted to be at the $10^{-4}$ level,
making this a particularly promising $b\to c\bar c d$-induced
decay mode for experimental searches at Belle-II.
Future measurements of these branching fractions could
therefore provide complementary tests of the significance
of the $W$-exchange topology and its destructive interference
with the $W$-emission topology.

Of particular interest are the pure $W$-exchange channels of
the $B\to{\bf B}_{6c}\bar{\bf B}'_{6c}$ decays, for which
we present the first predictions for their branching fractions:
\begin{eqnarray}
(b\to c\bar cs)\;\;&&{\cal B}(\bar B_s^0\to\Sigma_c^{(++,+,0)}\bar\Sigma_c^{(--,-,0)})
=(0.45^{+0.13}_{-0.11})\times10^{-4}\,,\nonumber\\
(b\to c\bar cd)\;\;&&{\cal B}(\bar B^0\to\Sigma_c^{++}\bar\Sigma_c^{--})
=(0.15\pm0.04)\times10^{-5}\,,\nonumber\\
(b\to c\bar cd)\;\;&&{\cal B}(\bar B^0\to\Xi_c^{*+}\bar\Xi_c^{*-})
=(0.12^{+0.04}_{-0.03})\times10^{-5}\,.
\end{eqnarray}
These predictions are comparable in magnitude to the
branching fractions of the corresponding pure $W$-exchange
channels in the $B\to{\bf B}_{\bar 3c}\bar{\bf B}'_{\bar 3c}$ sector, namely,
${\cal B}(\bar B_s^0\to\Lambda_c^+\bar\Lambda_c^-)=(0.55^{+0.16}_{-0.14})\times10^{-4}$ and
${\cal B}(\bar B^0\to\Xi_c^+\bar\Xi_c^-)=(0.20^{+0.06}_{-0.05})\times10^{-5}$,
induced by the $b\to c\bar cs$ and $b\to c\bar cd$ transitions, respectively.
Much like the recent observation of $\bar B_s^0\to\Lambda_c^+\bar\Lambda_c^-$,
future observations of these pure $W$-exchange channels
would provide further direct evidence for the non-negligible role of
the $W$-exchange mechanism in two-body doubly charmful baryonic $B$ decays.

According to Ref.~\cite{Geng:2024uxp}, the long-distance (LD) rescattering process
$\bar B_s^0\to D_s^+D_s^-\to\Lambda_c^+\bar\Lambda_c^-$,
mediated by $\Lambda$ baryon exchange, enhances the branching
fraction to a level compatible with the experimental data.
In contrast, ${\cal B}(\bar B_s^0\to\Sigma_c^+\bar\Sigma_c^-)$ remains at the $10^{-6}$ level,
despite the inclusion of an analogous LD contribution from
$\bar B_s^0\to D_s^+D_s^-\to\Sigma_c^+\bar\Sigma_c^-$,
mediated by $\Sigma^0$ baryon exchange.
This pronounced hierarchy is primarily attributed to the suppression factor
$(g_{D_s^+\Sigma_c^+\Sigma^0}/g_{D_s^+\Lambda_c^+\Lambda})^4\simeq 2.0\times10^{-3}$,
estimated using the central values of the strong coupling constants
$g_{D_s^+\Lambda_c^+\Lambda}=8.74^{+4.33}_{-3.51}$ and
$g_{D_s^+\Sigma_c^+\Sigma^0}=1.84^{+1.41}_{-1.27}$ entering the rescattering amplitudes.
A similar hierarchy emerges in the $b\to c\bar cd$-induced
decays when the LD rescattering contributions are included,
with ${\cal B}(\bar B^0\to\Xi_c^+\bar\Xi_c^-)>7\times10^{-5}$, whereas
${\cal B}(\bar B^0\to\Xi_c^{*+}\bar\Xi_c^{*-})\simeq10^{-7}$.
In sharp contrast, the short-distance (SD) $W$-exchange mechanism
considered in our analysis yields branching fractions
of comparable magnitudes for the antitriplet--antitriplet and sextet--sextet channels
induced by the same quark-level transition. To quantify these distinct patterns,
we introduce the ratios of branching fractions and obtain
\begin{eqnarray}
R_s&=&\frac{{\cal B}(\bar B_s^0\to\Sigma_c^+\bar\Sigma_c^-)}
{{\cal B}(\bar B_s^0\to\Lambda_c^+\bar\Lambda_c^-)}=0.8\pm 0.3\,,\nonumber\\
R_d&=&\frac{{\cal B}(\bar B^0\to\Xi_c^{*+}\bar\Xi_c^{*-})}
{{\cal B}(\bar B^0\to\Xi_c^+\bar\Xi_c^-)}=0.6^{+0.3}_{-0.2}\,,
\end{eqnarray}
which are substantially larger than the corresponding estimates inferred from the LD rescattering scenario
in Ref.~\cite{Geng:2024uxp}, where $R_s^{\rm LD}\sim 0.1$ and $R_d^{\rm LD}\sim 0.001$.
Future measurements of these two ratios would thus provide
valuable means of discriminating between the SD pure $W$-exchange
and LD rescattering mechanisms, thereby shedding light on
the underlying dynamics of two-body doubly charmful baryonic $B$ decays.

In summary, we have established the $SU(3)_f$ relations
for doubly charmful two-body baryonic $B$ decays
involving three classes of charmed-baryon pairs:
${\bf B}_{\bar 3c}\bar{\bf B}'_{\bar 3c}$, ${\bf B}_{6c}\bar{\bf B}'_{\bar 3c}
+{\bf B}_{\bar 3c}\bar{\bf B}'_{6c}$, and ${\bf B}_{6c}\bar{\bf B}'_{6c}$.
Taking into account moderate $SU(3)_f$ breaking of around $10\%$ 
per strange quark or antiquark in the $W$-emission amplitudes, 
we have obtained ${\cal B}(\bar B^0\to\Xi_c^+\bar\Lambda_c^-)
=(4.92^{+1.13}_{-0.87})\times10^{-4}$ and
${\cal B}(B^-\to\Xi_c^0\bar\Lambda_c^-)=(5.32^{+1.22}_{-0.94})\times10^{-4}$.
Although the central values are roughly half those obtained
in previous theoretical calculations, our results remain consistent with 
the experimental data within $0.8\sigma$ and $1.6\sigma$, respectively.
These differences motivate more precise experimental measurements 
to discriminate between the theoretical predictions.
The second class receives no $W$-exchange contributions within our $SU(3)_f$ framework
and is described by a common set of $W$-emission parameters.
The recently measured decays $B^-\to\Xi_c^{*+}\bar\Sigma_c^{--}$ and
$\bar B^0\to\Xi_c^{*0}\bar\Sigma_c^0$ exhibit the largest branching fractions,
of order $10^{-3}$, within the third class of the $b\to c\bar c s$-induced decay channels,
reflecting the $\sqrt{2}$ enhancement in their amplitudes dictated by the $SU(3)_f$ relations.
In particular, with ${\cal B}(\bar B^0\to\Sigma_c^0\bar\Sigma_c^0)\sim10^{-4}$,
this $b\to c\bar c d$-induced decay mode is promising for experimental searches at Belle II.
For the pure $W$-exchange channels, we have predicted
$R_s={\cal B}(\bar B_s^0\to\Sigma_c^+\bar\Sigma_c^-)/
{\cal B}(\bar B_s^0\to\Lambda_c^+\bar\Lambda_c^-)=0.8\pm0.3$ and
$R_d={\cal B}(\bar B^0\to\Xi_c^{*+}\bar\Xi_c^{*-})/
{\cal B}(\bar B^0\to\Xi_c^+\bar\Xi_c^-)=0.6^{+0.3}_{-0.2}$,
in sharp contrast to $R_s^{\rm LD}\sim0.1$ and $R_d^{\rm LD}\sim 0.001$
inferred from the LD rescattering scenario.
These ratios thus offer sensitive probes for distinguishing
short-distance $W$-exchange from long-distance rescattering.

\section*{ACKNOWLEDGMENTS}
YKH thanks the Tsung-Dao Lee Institute at Shanghai Jiao Tong University
for its hospitality during his visit. We thank Prof.~Jie-Sheng Yu,
Prof.~Chengping Shen, and Dr.~Yang Li for helpful discussions.
This work was supported in part by the National Natural Science
Foundation of China under Grants Nos.~12575101 and 12175128.
JW acknowledges support from the Shanxi Provincial Graduate Education
Innovation Program Project under Grant No.~2025XS111.

\end{document}